\newcommand{\diracslash}[1]{#1\llap{/\kern2pt}}

\newcommand{\be}{\begin{equation}}
\newcommand{\ee}{\end{equation}}
\newcommand{\bea}{\begin{eqnarray}}
\newcommand{\eea}{\end{eqnarray}}
\newcommand{\ba}[1]{\begin{array}{#1}}
\newcommand{\ea}{\end{array}}

\documentclass[prd,aps,floats,nofootinbib,tightenlines,showpacs,11pt]{revtex4}
\usepackage{epsfig,graphicx,pstricks}
\usepackage{psfrag}
\usepackage{color}
\usepackage{amsmath}
\usepackage{amsfonts}
\usepackage{amssymb}
\usepackage{textcomp}
\usepackage{multirow}
\usepackage{subfigure}
\usepackage{slashed}

\begin{document}

\title {An entropy-preserving quasiparticle model of \(2+1\)-flavour QCD matter}
\author{Guruprasad Kadam}
\affiliation{Department of Physics and Material Science and Engineering,  Jaypee Institute of Information Technology, A-10, Sector-62, Noida, UP-201307, India}
\email{guruprasadkadam18@gmail.com}

\date{\today} 
{\normalsize }
\def\be{\begin{equation}}
\def\ee{\end{equation}}
\def\bearr{\begin{eqnarray}}
\def\eearr{\end{eqnarray}}
\def\zbf#1{{\bf {#1}}}
\def\bfm#1{\mbox{\boldmath $#1$}}
\def\hf{\frac{1}{2}}
\def\sl{\hspace{-0.15cm}/}
\def\qpmomit#1{_{\!\rlap{$\scriptscriptstyle \backslash$}
{\scriptscriptstyle #1}}}
\def\vec#1{\mathchoice
        {\mbox{\boldmath $#1$}}
        {\mbox{\boldmath $#1$}}
        {\mbox{\boldmath $\scriptstyle #1$}}
        {\mbox{\boldmath $\scriptscriptstyle #1$}}
}

\begin{abstract}
	We develop an entropy-preserving quasiparticle model for QCD matter at
	finite baryon chemical potential. The model describes an interacting
	system of gluons and nearly massless quarks as a gas of noninteracting
	excitations with medium-dependent masses $m(T,\mu_B)$ and a background
	term $B(T,\mu_B)$. Requiring both the entropy density $s$ and the baryon
	number density $n_B$ to retain their ideal-gas occupation-number forms
	imposes an integrability condition that determines the finite-density
	continuation of the masses.  In this formulation  which preserves both ideal gas forms of $s$ and $n_B$, the second-order baryon
	susceptibility $\chi_2^B$ follows from the zero-density calibration
	without further fitting.  In our entropy-preserving model we retain the ideal-gas form of $s$ only and reconstruct the pressure by integrating it at fixed $\mu_B$ from a reference temperature. The resulting baryon density satisfies the Maxwell relation by construction and includes a correction $\Delta n_B$, which contributes $\mu_B\Delta n_B$ to the energy density. We calibrate the model to the $s$ and the second and fourth-order baryon susceptibilities $\chi_2^B$ and $\chi_4^B$, respectively. The resulting equation of state and trace anomaly broadly agree with HotQCD, with deviations from the Wuppertal--Budapest central values at higher temperatures. The squared sound speed $c_s^2$, however, misses the shallow minimum near the crossover. We also estimate baryon susceptibilities up to $6^{\mathrm{th}}$ order. We find that calibrated susceptibilities $\chi_2^B$ and $\chi_4^B$ are in broad agreement with the lattice results, whereas  $\chi_6^B$ is sensitive to the boundary conditions and the explicit sixth-order term in the effective coupling.  The susceptibility ratios estimated within our quasiparticle model also reproduce lattice results except at low temperatures where  the model fails due to absence of hadronic degrees of freedom with baryon number $|B|=1$.
\end{abstract}


\maketitle

\section{Introduction}

Quantum chromodynamics (QCD) is the quantum field theory that describes nuclear matter in terms of quarks and gluons as the fundamental particles. Nuclear matter exhibit various phases depending on temperature and density. Understanding the thermodynamic properties of various phases of nuclear matter is an active area of research. In the QCD phase diagram, a plot of temperature T against baryon chemical potential $\mu_B$ , experimentally accessible regions are the low temperature hadronic phase and high temperature quark-gluon-plasma phase (QGP). 

Lattice quantum chromodynamics (LQCD) is the first-principle approach to understanding the physics of these two phase. At vanishing baryon chemical potential, QCD with physical quark masses undergoes a smooth crossover from hadronic matter to a quark--gluon plasma (QGP)~\cite{HotCrossover}. Continuum lattice calculations determine the equation of state of $2+1$-flavour QCD across this region~\cite{Borsanyi:2013bia,HotQCD:2014kol}, however, extending this information to finite baryon chemical potential $\mu_B$ requires knowledge of how the pressure varies away from the $\mu_B=0$ axis. Lattice calculations constrain this dependence through fluctuations of conserved charges~\cite{Borsanyi:2011sw,Bellwied:2015lba}, Taylor expansions of the pressure~\cite{Bazavov:2017dus}, and expansions about a shifted temperature~\cite{BorsanyiTprime,Abuali:2025tbd}. 

At high temperature, soft gauge fields complicate the weak-coupling expansion of the pressure~\cite{Linde:1980ts,Gross:1980br,Kajantie:2002wa}. Hard-thermal-loop (HTL) resummation incorporates medium effects into propagators and vertices~\cite{Braaten:1989kk,Andersen:1999fw,Andersen:2010ct}. In a related approach, Blaizot, Iancu, and Rebhan derived expressions for the entropy and quark density in terms of dressed propagators within a two-loop skeleton approximation~\cite{BIRentropy}. This provides a microscopic motivation for studying the entropy in terms of plasma excitations.

The early quasiparticle  models described an interacting system of gluons and nearly massless quarks as a gas of noninteracting excitations with medium-dependent masses $m(T,\mu_B)$~\cite{Goloviznin:1992ws,Peshier:1994zf}. Pure-glue lattice calculations~\cite{Engels:1990vr,Boyd:1996bx,Borsanyi:2012ve} provided benchmarks for studies of the thermodynamic properties of gluon plasma and its trace anomaly~\cite{Rischke:1992uv,Rischke:1992rk,Castorina:2011ja,Buisseret:2010mb}. Other studies used a gluonic mass gap to describe pure-gauge thermodynamics~\cite{Gogokhia:2014yra} or extracted quasiparticle masses from lattice thermodynamics with dynamical quarks~\cite{Plumari:2011mk}. 

Gorenstein and Yang pointed out that naive quasiparticle models with medium dependent masses are  thermodynamically inconsistent and introduced first consistent model which preserved the Legendre structure\cite{gorenstein1995gluon}.  Peshier, K\"ampfer, and Soff extended this model at finite-density\cite{Peshier:1999ww,PeshierExtension} in which the Maxwell relation  gives a flow equation for the effective coupling. Comparisons with two-flavor lattice data tested this construction through pressure coefficients and flavor susceptibilities~\cite{Bluhm:2004xn,BluhmFlavor}. Ma et al.\ and Qian et al.\ examined how the consistency condition changes when the masses also depend on momentum~\cite{Ma:2018bwf,QianFinite}. Further approaches incorporated Polyakov-loop dynamics~\cite{Oliva:2013zda}, effective fugacities~\cite{Chandra:2007ca,Chandra:2009bj,Chandra:2011en}, or finite spectral widths~\cite{Peshier:2005pp,Cassing:2007yg,Cassing:2007nb,Cassing:2008nn}. Even within a description based on thermal masses, different prescriptions for imposing thermodynamic consistency lead to different relations between the quasiparticle distributions and the equation of state~\cite{Biro:2001ug,Bannur:2006hp,Bannur:2012cf,GardimFinite}.

Gorenstein-Yang model\cite{gorenstein1995gluon} maintain the thermodynamic consistency by introducing a background term whose structure is fixed by the requirement that standard thermodynamic relations hold. In this model, both entropy density and the number density retain their ideal-gas occupation-number which imposes an integrability condition that determines the finite-density continuation of the masses. In this paper, we develop a quasiparticle model by keeping the ideal-gas form of the entropy density only but relax the ideal-gas condition on the number density.  An important precedent for relaxing the number-density condition is the Gorenstein-Yang type solution (GY2) of Gardim and Steffens~\cite{GardimFinite}. It preserves the statistical expressions for the entropy and internal energy while modifying the pressure and particle number. Here we specify the quasiparticle entropy and a reference pressure $P_*(\mu_B)$ for $2+1$-flavour QCD. Integration at fixed $\mu_B$ determines the pressure, and differentiation gives a correction $\Delta n_B$ to the occupation-number density. The energy density then acquires the correction $B+\mu_B\Delta n_B$. We quantify the contribution of $\Delta n_B$ to the total density and examine how the reference pressure and the chemical-potential dependence of the masses affect the sixth-order baryon susceptibility after calibration to $s/T^3$, $\chi_2^B$, and $\chi_4^B$.

We organize the paper as follows. Section~\ref{secII} we develop entropy preserving quasiparticle model quark-gluon plasma.  Section~\ref{secIII} presents parametrization of the quasiparticle model, its  the calibration and comparisons with lattice QCD.  Sec.~\ref{secIV} we summarize our conclude.

\section{Quasiparticle model}
\label{secII}
In the quasiparticle model, QCD matter consisting of an interacting gas of massless gluons and nearly massless quarks can be effectively described by a non-interacting gas of massive gluons and  quarks quasiparticles having same quantum numbers as that of quarks and gluons. Thermodynamic properties of such an ideal gas with the Hamiltonian $H$ and the conserved charge number operator $N$,  can be obtained from the grand canonical partition function $Z_{\text{GCE}}$

\begin{equation}	
	Z_{\text{GCE}}=\text{Tr}\:e^{-\beta(H-\mu N)}
\end{equation}
where $\beta=1/T$ and $\mu$ is the chemical potential. In this work, we will only consider  the chemical potential $\mu_B$ corresponding to the baryon number conservation. The ideal gas expressions for the thermodynamic quantities, namely pressure (P), number density (n), entropy density ($s$),  and energy density ($\epsilon$) are given by,

\begin{align}
	P^{\mathrm{id}}(T,\mu_B)
&=P_g^{\mathrm{id}}+\sum_f P_f^{\mathrm{id}}
\\
	\epsilon^{\mathrm{id}}(T,\mu_B)
&=\epsilon_g^{\mathrm{id}}+\sum_f \epsilon_f^{\mathrm{id}}
\\
	n^{\mathrm{id}}(T,\mu_B)
&=n_g^{\mathrm{id}}+\sum_f n_{f}^{\mathrm{id}}
\\
	s^{\mathrm{id}}(T,\mu_B)
&=s^{\mathrm{id}}_g+\sum_f s^{\mathrm{id}}_f
\label{eq:thermo}
\end{align}

where,

\begin{align}
	P_g^{\mathrm{id}}
	&=
	\frac{d_g}{6\pi^2}
	\int_0^\infty dk\,
	\frac{k^4}{E_g(k)}f_g(k),
	\\
	P_f^{\mathrm{id}}
	&=
	\frac{d_f}{6\pi^2}
	\int_0^\infty dk\,
	\frac{k^4}{E_f(k)}
	\left[f_f^+(k)+f_f^-(k)\right],
\end{align}

\begin{align}
	n_g^{\mathrm{id}}
	&=
	\frac{d_g}{2\pi^2}
	\int_0^\infty dk\,k^2 f_g(k),
	\\
	n_f^{\mathrm{id}}
	&=
	\frac{d_f}{2\pi^2}
	\int_0^\infty dk\,k^2
	\left[f_f^+(k)-f_f^-(k)\right].
\end{align}

\begin{align}
	s_g^{\mathrm{id}}
	&=
	\frac{d_g}{2\pi^2}
	\int_0^\infty dk\,k^2
	\left[
	(1+f_g)\ln(1+f_g)-f_g\ln f_g
	\right],
	\\
	s_f^{\mathrm{id}}
	&=
	-\frac{d_f}{2\pi^2}
	\int_0^\infty dk\,k^2
	\sum_{\sigma=\pm}
	\left[
	f_f^\sigma\ln f_f^\sigma
	+(1-f_f^\sigma)\ln(1-f_f^\sigma)
	\right].
\end{align}

\begin{align}
	\epsilon_g^{\mathrm{id}}
	&=
	\frac{d_g}{2\pi^2}
	\int_0^\infty dk\,k^2 E_g(k)\,f_g(k),
	\\
	\epsilon_f^{\mathrm{id}}
	&=
	\frac{d_f}{2\pi^2}
	\int_0^\infty dk\,k^2 E_f(k)
	\left[f_f^+(k)+f_f^-(k)\right],
\end{align}

In the above expressions, $E_{g,f}=\sqrt{k^2+m_{g,f}^2}$,  $f=u,d,s$. $\mu_f (=\mu_B/3)$ is the quark chemical potential. The degeneracies are $d_g=16$ for the (transverse) gluons and $d_f=6$ for each quark flavor. The gluon and quark distribution functions are

\begin{equation}
	f_g(k)=\frac{1}{e^{\beta E_g(k)}-1},
	\end{equation}
	
	\begin{equation}
	f_f^\pm(k)=\frac{1}{e^{\beta[E_f(k)\mp\mu_f]}+1},
	\end{equation}
respectively. The superscripts $+$ and $-$ denote quarks and antiquarks, respectively.

When the masses depend on $T$ and $\mu_B$, derivatives of the ideal-gas pressure contain additional terms from the mass derivatives. Following Gorenstein and Yang~\cite{gorenstein1995gluon} and the finite-density extension of Ref.~\cite{Peshier:1999ww}, we first consider a background term $B(T,\mu_B)$ such that

\begin{equation}
	P(T,\mu_B)=P_{\mathrm{id}}(T,\mu_B)-B(T,\mu_B)
	\end{equation}
	
	\begin{equation}
		\epsilon(T,\mu_B)=\epsilon_{\mathrm{id}}(T,\mu_B)+B(T,\mu_B)
\end{equation}

 This model requires that the entropy and number density preserve their ideal gas form and are evaluated using the prescribed masses $m_i(T,\mu_B)$:

\begin{align}
s(T,\mu_B)&=s_{\mathrm{id}}(T,\mu_B)\nonumber\\
	&=
	\left.
	\frac{\partial P_{\mathrm{id}}}{\partial T}
	\right|_{\mu_B,\{m_i^2\}},
	\label{cond1}
	\end{align}
	
	\begin{align}
	n(T,\mu)&=n_{\mathrm{id}}(T,\mu_B)\nonumber\\
	&=
	\left.
	\frac{\partial P_{\mathrm{id}}}{\partial\mu_B}
	\right|_{T,\{m_i^2\}}.
	\label{cond2}
\end{align}

These requirements lead to
\begin{equation}
	\sum_f \bigg(\frac{\partial s_{\text{id}}}{\partial m_f^2}\frac{\partial m_f^2}{\partial\mu_B}-\frac{\partial n_{\text{id}}}{\partial m_f^2}\frac{\partial m_f^2}{\partial T}\bigg)=0
\end{equation}
For masses expressed through an effective coupling, this becomes a flow equation determining its finite-density continuation. At $\mu_B=0$ the consistency requirement determines the background term $B(T)$\cite{gorenstein1995gluon}, whereas at finite $\mu_B$ it constrains the finite-density continuation as well as $B(T,\mu_B)$\cite{Peshier:1999ww,PeshierExtension}.

However, if we relax the condition on the number density \eqref{cond2}, the entropy preserving condition \eqref{cond1} leads to the pressure 

\begin{equation}
P(T,\mu_B)= P_*(\mu_B)+\int_{T_*}^{T}dt\,s_{\mathrm{id}}\bigl(t,\mu_B;\{q_i(t,\mu_B)\}\bigr).
	\label{eq:pressure_reconstruction}
\end{equation}
where $T_*$ is a reference temperature. The integration is performed at fixed physical baryon chemical
potential. The function $P_*(\mu_B)$ specifies the pressure at the reference temperature and is an independent boundary input. The background term $B(T,\mu_B)$ satisfies
\begin{equation}
	\left.\frac{\partial B}{\partial T}\right|_{\mu_B}=\sum_f
	\left.
	\frac{\partial P_{\mathrm{id}}}{\partial m_f^2}
	\right|_{T,\mu_B,\{m^2_{f\ne h}\}}
	\left.\frac{\partial m_f^2}{\partial T}\right|_{\mu_B}.
	\label{eq:background_temperature}
	\end{equation}

 With $n_B=\left.\frac{\partial P}{\partial\mu_B}\right|_{T}$ we get
\begin{equation}
	n_B=n_{\mathrm{id}}^B+\Delta n_B,
	\label{eq:baryon_decomposition}
\end{equation}
where
\begin{equation}
		\Delta n_B	=
		\sum_f
		\frac{\partial P_{\mathrm{id}}}{\partial m_f^2}
		\frac{\partial m^2_f}{\partial\mu_B}
		-
		\frac{\partial B}{\partial\mu_B}.
	\label{eq:density_correction}
\end{equation}
  The energy density takes the form
\begin{equation}
		\epsilon=\epsilon_{\mathrm{id}}+B+\mu_B\Delta n_B.
\end{equation}
This follows from $\epsilon=Ts-P+\mu_B n_B$. In the GY2 prescription of Ref.~\cite{GardimFinite}, the additional pressure and density contributions cancel in the internal energy. In our notation, such a cancellation would require $B+\mu_B\Delta n_B=0$. Equation~\eqref{eq:background_temperature} fixes only the temperature derivative of $B$ and imposes no such constraint.

At zero chemical potential, the temperature condition
in Eq.~\eqref{eq:background_temperature} is the usual
Gorenstein--Yang consistency condition
\cite{gorenstein1995gluon}. In the standard finite-density
 construction \cite{Peshier:1999ww}, cancellation of mass-derivative terms
is also imposed in the chemical-potential direction,
yielding $n_B=n_{\mathrm{id}}^B$ and an integrability condition
that constrains the mass continuation. Here, that restriction is relaxed by allowing
$\Delta n_B\ne0$, while Maxwell's relation remains satisfied
through Eq.~\eqref{eq:pressure_reconstruction}.

The other thermodynamic quantities are given by standard thermodynamic relations. The trace anomaly is
\begin{equation}
	I(T,\mu_B)=\epsilon(T,\mu_B)-3P(T,\mu_B).
\end{equation}
At zero chemical potential, the sound speed is
\begin{equation}
	c_s^2(T,0)
	=
	\frac{s(T,0)}
	{T\,\partial s(T,0)/\partial T}.
\end{equation}
At finite density, the sound speed along constant entropy per
baryon is evaluated as
\begin{equation}
	c_s^2
	=
	\frac{
		n_B^2 P_{TT}
		-2s n_B P_{T\mu_B}
		+s^2 P_{\mu_B\mu_B}
	}{
		(Ts+\mu_B n_B)
		\left(P_{TT}P_{\mu_B\mu_B}-P_{T\mu_B}^2\right)
	}.
\end{equation}
where $P_{x,y}=\frac{\partial^2 P}{\partial x\partial y}$,  with $x,y= T,\mu_B$.

Here $\mu_B$ is the only independent chemical potential. Lattice calculations along strangeness-neutral isentropes also account for the chemical potentials required to maintain the charge constraints~\cite{BollwegSound}. These constraints matter when comparing sound speeds at finite density.

We use the standard lattice normalization of the baryon susceptibilities~\cite{Borsanyi:2011sw,Bazavov:2017dus},
\begin{equation}
	\chi_n^B(T)
	=
	\left.
	\frac{\partial^n(P/T^4)}
	{\partial(\mu_B/T)^n}
	\right|_{\mu_B=0}
	=
	T^{n-4}
	\left.
	\frac{\partial^nP}{\partial\mu_B^n}
	\right|_{\mu_B=0}.
\end{equation}

Defining
\begin{equation}
	S_n(T)
	=
	\left.
	\frac{\partial^n}
	{\partial\mu_B^n}
	s_{\mathrm{id}}\bigl(T,\mu_B;\{q_i(T,\mu_B)\}\bigr)
	\right|_{\mu_B=0},
\end{equation}
where the derivatives include the chemical-potential dependence
of the masses, the pressure reconstruction \eqref{eq:pressure_reconstruction}  gives
\begin{align}
	T^2\chi_2^B(T)
	&=
	T_*^2\chi_{2,*}^B+\int_{T_*}^{T}dt\,S_2(t),
	\\
	\chi_4^B(T)
	&=
	\chi_{4,*}^B+\int_{T_*}^{T}dt\,S_4(t).
\end{align}

\section{Results and discussion}
\label{secIII}
We use the phenomenological squared-mass ansatz\cite{Peshier:1999ww}
\begin{align}
	m_g^2(T,\mu_B)
	&=
	\frac{3}{4}G^2(T,\mu_B)
	\left(T^2+\frac{\mu_B^2}{9\pi^2}\right),
	\\
	m_{u,d}^2(T,\mu_B)
	&=
	\frac{1}{3}G^2(T,\mu_B)
	\left(T^2+\frac{\mu_B^2}{9\pi^2}\right),
	\\
	m_s^2(T,\mu_B)
	&=
	m_{u,d}^2(T,\mu_B)+m_{s0}^2,
	\qquad m_{s0}=0.095~\mathrm{GeV}.
\end{align}
We neglect light current-quark masses. These relations use HTL-inspired thermal mass ratios; they are employed as a phenomenological parametrization rather than a controlled perturbative approximation near the crossover. The coupling $G^2(T,\mu_B)$ is prescribed as

\begin{equation}
	G^2(T,\mu_B)
	=
	g_0(T)+\frac{g_2(T)}{2}x^2
	+\frac{g_4(T)}{24}x^4.
	\label{eq:coupling_expansion}
\end{equation}
where $x=\mu_B/T$.  The functions $\ln g_0(T)$, $g_2(T)$ and $g_4(T)$ are determined by fitting the lattice data. At finite $\mu_B$ the reference pressure is an entire function and we choose it  as
\begin{equation}
	P_*(\mu_B)
	=
	p_*T_*^4
	+\frac{T_*^2\chi_{2,*}^B}{2}\mu_B^2
	+\frac{\chi_{4,*}^B}{24}\mu_B^4,
	\label{eq:reference_pressure}
\end{equation}
with\cite{HotQCD:2014kol,JahanParotto2025}
\begin{align}
	T_* &=135~\mathrm{MeV},
	&
	p_* &=0.481,
	\\
	\chi_{2,*}^B&=0.0340512,
	&
	\chi_{4,*}^B&=0.0370283.
\end{align}
We set the higher-order coefficients of $P_*$  to zero as a model assumption.

\begin{figure}[htbp]
	\centering
	\includegraphics[width=\textwidth]{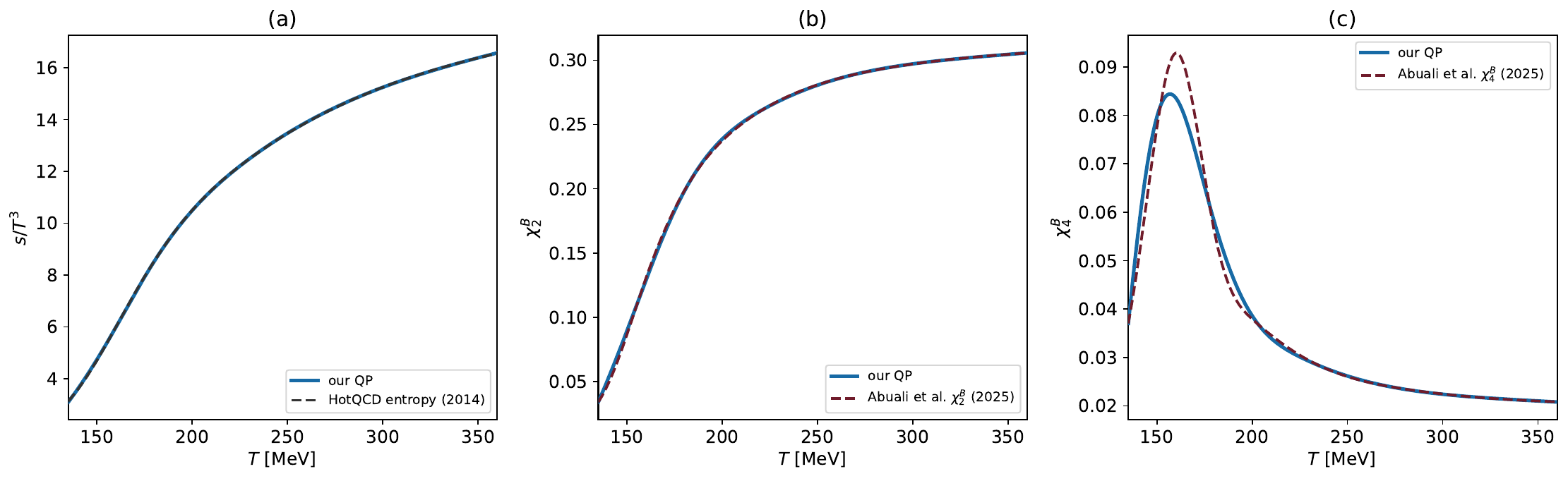}
	\caption{The calibration of the effective couplings appearing in Eq.\eqref{eq:coupling_expansion}. $\ln g_0(T)$ is determined by fitting the zero-density entropy density $s/T^3$ to the HotQCD  continuum  (2+1) -flavor equation of state results at zero chemical potentials~\cite{HotQCD:2014kol}. The susceptibility inputs are taken from the public	reconstruction dataset~\cite{JahanParotto2025}, with the reconstruction procedure and underlying lattice calculations described in Refs.~\cite{Abuali:2025tbd, Bellwied:2015lba}. }
	\label{fig:coupling_fit}
\end{figure}

Earlier quasiparticle studies used Taylor coefficients to test the finite-density continuation of a coupling fixed at zero density~\cite{Bluhm:2004xn,BluhmFlavor}. Here the second- and fourth-order coefficients enter the calibration itself. Consequently, agreement with these two susceptibilities measures the quality of the fit.

The calibration of the effective coupling is shown in Fig.~\ref{fig:coupling_fit}. In panel (a), $\ln g_0(T)$ is determined by fitting the  entropy density $s/T^3$ at $\mu_B=0$ to the HotQCD results~\cite{HotQCD:2014kol}. With $g_0(T)$ fixed, $g_2(T)$ is fitted to the reconstructed baryon susceptibility $\chi_2^B(T)$~\cite{JahanParotto2025}, as shown in panel (b). Subsequently, with $g_0(T)$ and $g_2(T)$ fixed, $g_4(T)$ is fitted to the reconstructed $\chi_4^B(T)$ in panel (c). 

The fitted model reproduce $s/T^3$ and $\chi_2^B$ with  RMS relative deviations from the calibration inputs  $0.29\%$ and $1.48\%$, respectively. Model also reproduces $\chi_4^B$ along with the  peak and subsequent decrease, although  there are substantial deviations near the peak. The RMS relative deviations from the calibration inputs is about $3.87\%$ .

\begin{figure}[htbp]
	\centering
	\includegraphics[width=\textwidth]{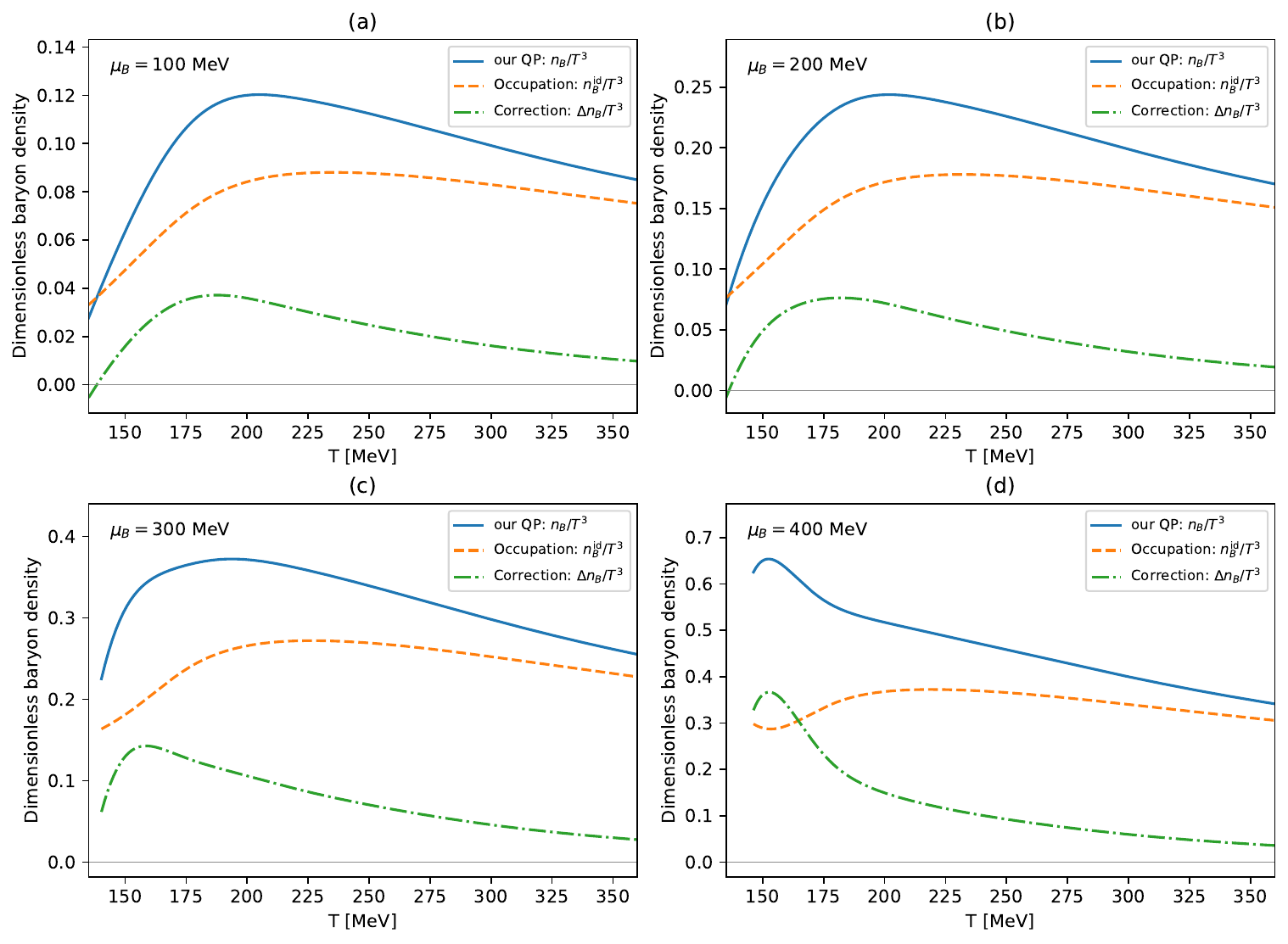}
	\caption{Scaled full baryon density $n_B$ \eqref{eq:baryon_decomposition} and individual contributions, $n_B^{\mathrm{id}}$ and $\Delta n_B$ in the baryon density decomposition  at different baryon chemical potentials.}
	\label{fig:number_density}
\end{figure}

Figure~\ref{fig:number_density} shows  the baryon density $n_B=n_{\mathrm{id}}^B+\Delta n_B$, for  $\mu_B=$ $100$, $200$, $300$, and $400$ MeV. The full thermodynamic density is obtained from the 
derivative of the reconstructed pressure with respect to $\mu_B$, whereas
$n_{\mathrm{id}}^B$ is evaluated from the quasiparticle occupation-number integral using the same medium-dependent masses. Their difference, $\Delta n_B$, represents the additional response associated with the mass dependence
and background contribution.

The correction is predominantly positive increasing the baryon density relative
to its ideal-quasiparticle contribution. Small negative values occur near the lower-temperature boundary for $\mu_B=100$ and $200$ MeV. This negative sign can be traced to the reference condition at $T_*=135$~MeV. At this temperature the density correction \eqref{eq:density_correction} reduces to

\begin{equation}
	\Delta n_B(T_*,\mu_B)= P_*'{\mu_B}-n_{\mathrm{id}}^B(T_*,\mu_B)
	\end{equation}

For the parametrization considered in this work, $n_{\mathrm{id}}^B(T_*,\mu_B)$ exceeds $P_*'{\mu_B}$ yielding $\Delta n_B$ negative. This behavior, however, characterizes the decomposition within the present model and does not by itself indicate a thermodynamic instability.

\begin{figure}[htbp]
	\centering
	\includegraphics[width=\textwidth]{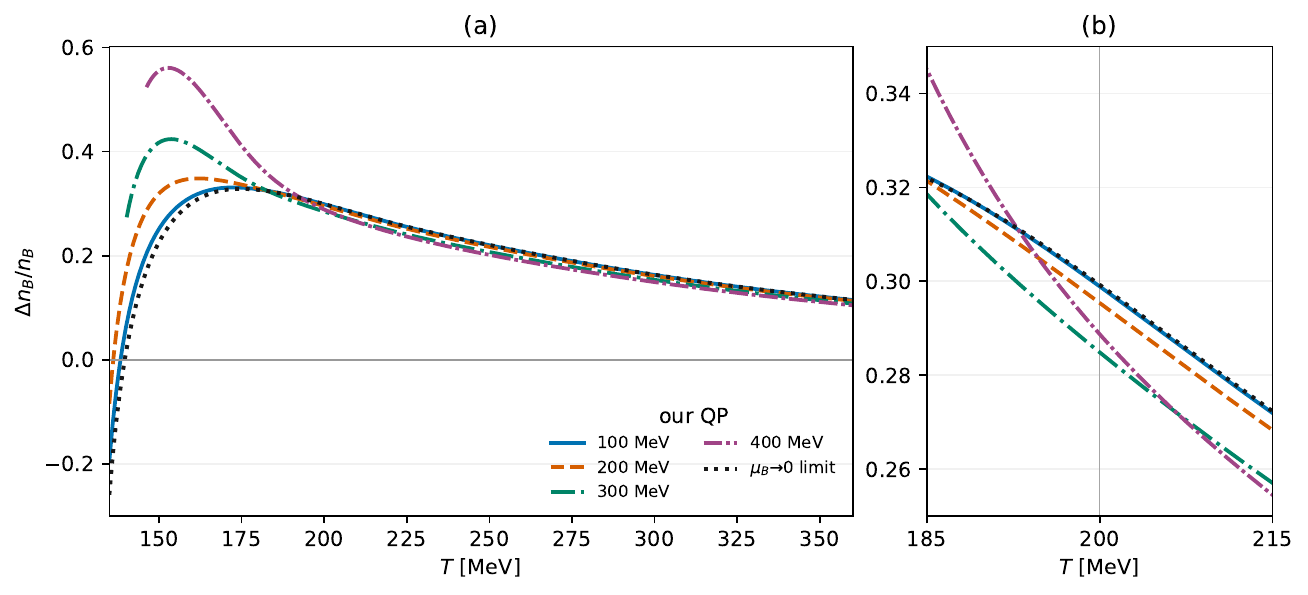}
	\caption{Ratio of baryon number correction to full baryon number density at different $\mu_B$. Panel (a) show the full temperature range, whereas panel (b) shows magnified graph around $T=200$ MeV.}
	\label{fig:nb_fraction}
\end{figure}

At $T=200$ MeV, $\Delta n_B/T^3$ is approximately $0.036$, $0.072$, $0.106$, and $0.149$ for $\mu_B=100,200, 300$ and $400$ MeV , respectively,
corresponding to  $\sim 30\%$ of the full baryon density $n_B/T^3$. At higher temperatures, its relative importance decreases; at $T=300$ MeV, it contributes approximately $16\%$. Fig. \ref{fig:nb_fraction} shows relative importance of $\Delta n_B$ compared to the full baryon density $n_B$.

The increasingly pronounced low-temperature correction at larger chemical potential reflects the sensitivity to the assumed finite-density mass continuation and reference
pressure.  These results quantify the correction within the present parametrization rather than establish an independently validated QCD contribution.
In particular, the separation into $n_{\mathrm{id}}^B$ and $\Delta n_B$ depends on the quasiparticle description. QCD fixes the total baryon density $n_B$, while our quasiparticle model defines how much of that density we assign to $\Delta n_B$. Its magnitude and sign characterize the model decomposition.

\begin{figure}[htbp]
	\centering
	\includegraphics[width=\textwidth]{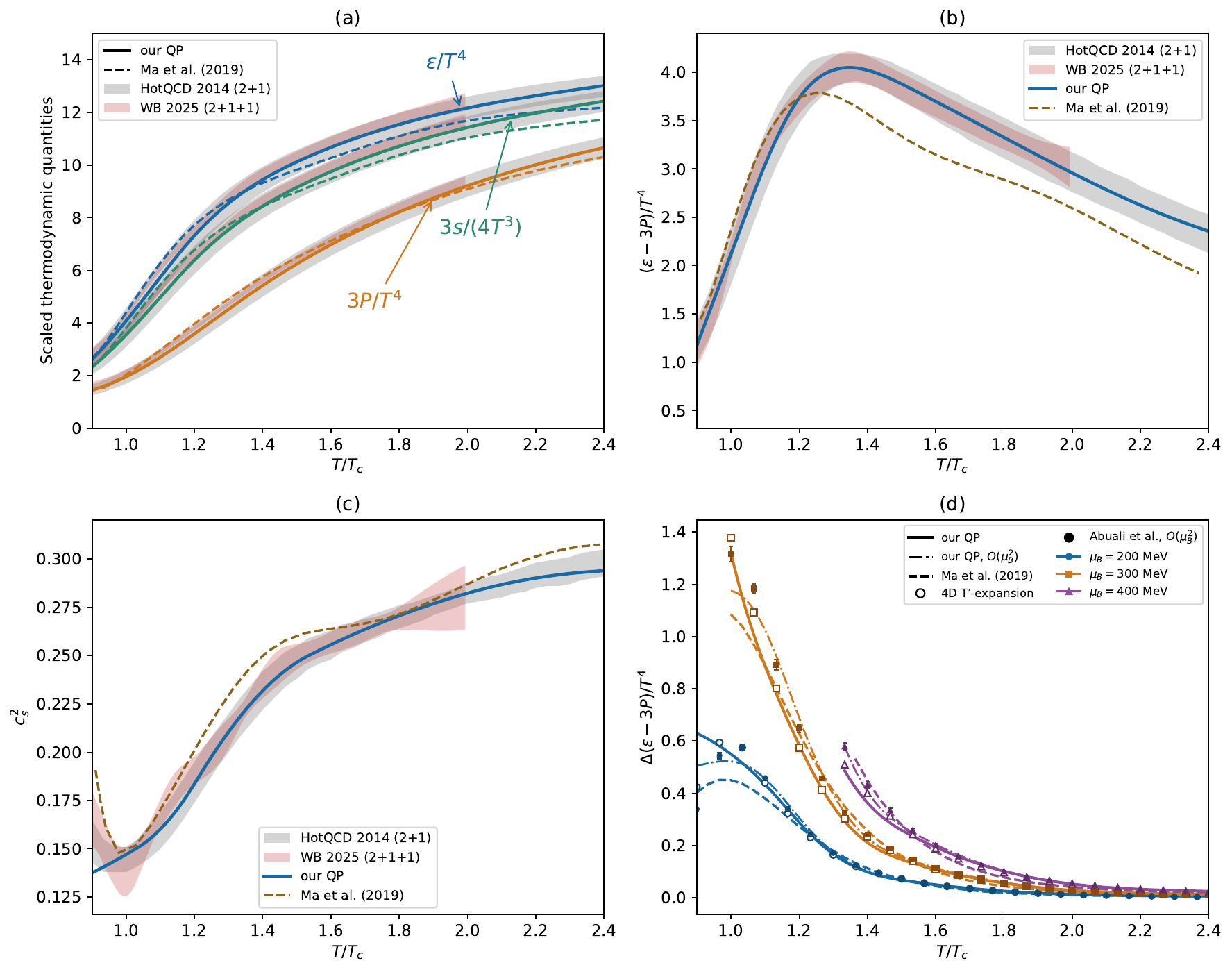}
	\caption{Panels (a)–(c):Comparison of our quasiparticle model  at zero chemical potentials with the continuum equations of state from HotQCD results for (2+1)-flavors\cite{HotQCD:2014kol} and Wuppertal–Budapest results for (2+1+1)-flavors including dynamical charm\cite{Borsanyi:2025dyp}.   Dashed curve corresponds to quasiparticle model of ref.\cite{Ma:2018bwf}. Panel (d): Finite-density trace-anomaly difference, $\Delta I/T^4=[I(T,\mu_B)-I(T,0)]/T^4$, for $\mu_B=200$, $300$, and $400$ MeV compared to lattice results\cite{Abuali:2025tbd} and the quasiparticle model of ref.\cite{Ma:2018bwf}. Solid circles corresponds to $O(\mu_B^2)$ results Open circles corresponds to   lattice-based estimates from the generalized \(T'\)-expansion scheme.}
	\label{fig:thermodynamics}
\end{figure}

Figure~\ref{fig:thermodynamics} compares the thermodynamic
observables obtained from our quasiparticle model with  HotQCD results for (2+1)-flavors\cite{HotQCD:2014kol} and Wuppertal–Budapest results for (2+1+1)-flavors including dynamical charm\cite{Borsanyi:2025dyp}.  We  also compare our quasiparticle model with that of  quasiparticle model of Ma et al.~\cite{Ma:2018bwf} which includes the momentum dependence in the quasiparticle masses along with $T$ and $\mu_B$. Panel (a) shows $\epsilon/T^4$, $3s/(4T^3)$, and $3P/T^4$
at $\mu_B=0$.  Our results are in broad agreement with the HotQCD thermodynamics although they deviate from the Wuppertal--Budapest central values, particularly at higher temperatures. Two features of the comparison are relevant. First, fitting the HotQCD entropy constrains both $P$ and $\epsilon$ through Eq.~\eqref{eq:pressure_reconstruction} and the reference pressure. Second, the Wuppertal--Budapest calculation shown here includes dynamical charm, whose contribution grows at high temperature~\cite{Borsanyi:2025dyp}. The earlier $2+1$-flavour calculation by the same collaboration~\cite{Borsanyi:2013bia} provides a benchmark with the same flavour content as our model.

Panel (b) shows the trace anomaly, $(\epsilon-3P)/T^4$ comparison of our model with the lattice results. Our model again is in broad agreement with the HotQCD lattice results over a wide range of temperatures.  Model reproduces its rise, broad maximum, and subsequent decrease, with the maximum occurring near $T\simeq190$ MeV (for $T_c=150$ MeV). The resulting curve lies above the Ma et al.\ model over
much of the temperature interval above the maximum. Panel (c) presents the squared sound speed. Although the model describes its increase towards higher temperatures, it does not reproduce the shallow interior minimum near the crossover exhibited by the lattice central values. This limitation illustrates the sensitivity of derivative observable to the temperature dependence of the fitted mass functions.

The generalized $T'$ expansion used for the lattice comparison~\cite{Abuali:2025tbd} extends the shifted-temperature approach of Ref.~\cite{BorsanyiTprime}. Recent work compares expansions along contours of constant normalized baryon density and constant entropy density~\cite{BorsanyiSchemes}. In Eq.~\eqref{eq:pressure_reconstruction}, entropy preservation refers to the functional form of $s$. Its value varies along the integration path at fixed $\mu_B$.

Panel (d) shows the finite-density trace-anomaly difference, $\Delta I/T^4=[I(T,\mu_B)-I(T,0)]/T^4$, for $\mu_B=200$, $300$, and $400$ MeV. Solid curves represent the full model, while dash-dotted curves denote its
$O(\mu_B^2)$ truncation. The latter broadly follows the central lattice values\cite{Abuali:2025tbd}. The full model develops larger deviations at low temperature, increasingly pronounced at larger chemical potential.  The remaining discrepancies show that agreement with the zero-density calibration inputs does not, by itself, validate the higher-order finite-density continuation.

\begin{figure}[htbp]
	\centering
	\includegraphics[width=\textwidth]{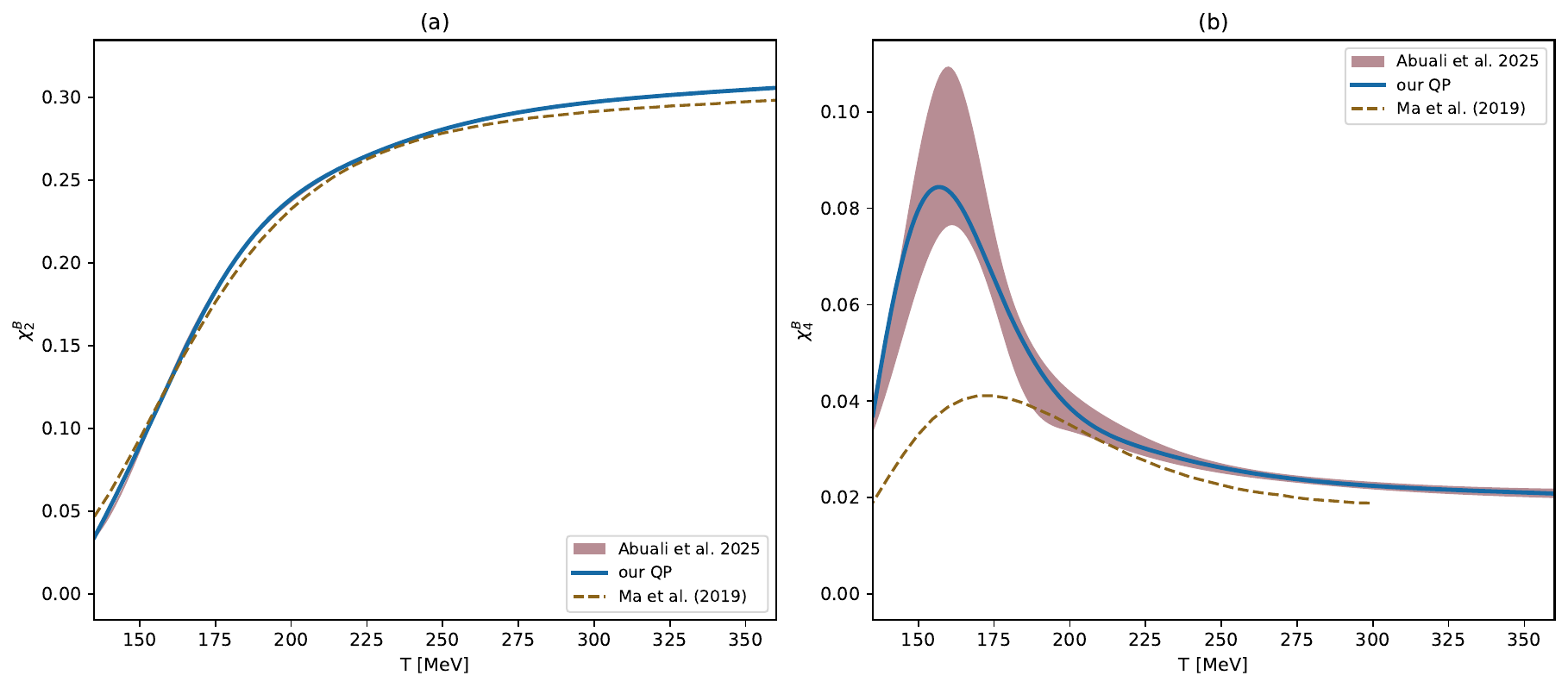}
	
	\vspace{0.2cm}
	\includegraphics[width=0.55\textwidth]{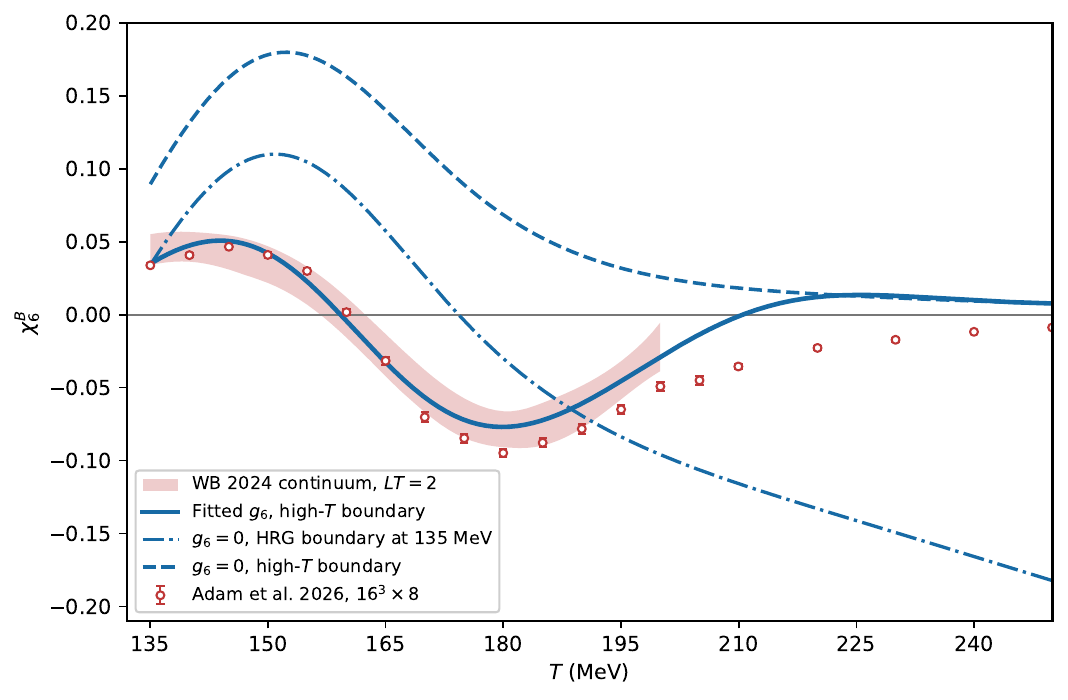}
	
	\caption{Top panel: Baryon-number susceptibilities $\chi_2^B$ and $\chi_4^B$ compared to lattice QCD results\cite{Abuali:2025tbd}. Bottom Panel: $\chi_6^B$ compared with the lattice results.  Red band corresponds to continuum extrapolation at fixed  LT=2 \cite{Borsanyi:2023wno}. Open red points with statistical errors are the tabulated results of ref. \cite{Adam:2025phc}. The solid blue curve corresponds to our quasiparticle model with $g_6(T)$  fitted  to the lattice results of ref.\cite{Borsanyi:2023wno}, whereas the dashed blue curve corresponds $g_6(T)=0$.  The three QP curves share the same lower-order calibration. The solid curve fits  $g_6(T)$  using the high-temperature boundary prescription  $\chi_6^B\rightarrow 0$. The dashed curve sets $g_6(T)=0$  and uses the same prescription. The dash-dotted curve also sets  $g_6(T)=0$  and instead fixes  $\chi_6^B(135\:\mathrm{MeV})$  to its hadron-resonance-gas (HRG) value.}
	\label{fig:susceptibilities}
\end{figure}

Figure~\ref{fig:susceptibilities} compares the baryon susceptibilities at $\mu_B=0$ obtained from our quasiparticle model and compared with the lattice results~ \cite{Abuali:2025tbd, Borsanyi:2023wno,Adam:2025phc} and with the quasiparticle model of reference ~\cite{Ma:2018bwf} .  The comparison demonstrates that the calibrated model captures the qualitative temperature dependence of both susceptibilities, although quantitative differences remain,
particularly for $\chi_4^B$.  Panel (a) shows $\chi_2^B$, which increases through the crossover region and gradually flattens at higher temperatures. 

Panel (b) shows $\chi_4^B$, which is more sensitive to
the chemical-potential dependence of the quasiparticle masses and the background contribution. Our model produces a pronounced maximum near $T\simeq157$ MeV close to the lattice value which peaks at $T\simeq160$ MeV, followed by a decrease with increasing temperature.  Ma et al.\ model produces a lower and broader maximum. This comparison should be read in light of the calibration choices of the two models. Our model fit includes both $\chi_2^B$ and $\chi_4^B$, whereas Ma et al. calibrated to second-order susceptibilities and then calculated $\chi_4^B$.

Panel (c) compares $\chi_6^B$ with the lattice results of Refs.~\cite{Borsanyi:2023wno,Adam:2025phc}. Earlier lattice calculations also determined sixth-order baryon fluctuations near the crossover~\cite{Bazavov:2017dus,HotCumulants}. For this comparison we extend Eq.~\eqref{eq:coupling_expansion} by $g_6(T)x^6/6!$. Differentiating Eq.~\eqref{eq:pressure_reconstruction} six times gives
\begin{equation}
 \frac{\chi_6^B(T)}{T^2}
 =\frac{\chi_6^B(T_*)}{T_*^2}+\int_{T_*}^{T}dt\,S_6(t).
 \label{eq:sixth_boundary}
\end{equation}
The quartic reference pressure in Eq.~\eqref{eq:reference_pressure} has zero sixth derivative. For the sixth-order study we therefore specify the integration constant separately, leaving the lower-order calibration unchanged. At fixed $S_6$, changing this constant shifts $\chi_6^B(T)$ by a term proportional to $T^2$. A change in $g_6(T)$ can also change the integrand.

With $g_6=0$, the high-temperature prescription $\chi_6^B\to0$ gives a positive susceptibility throughout the plotted range (dashed curve). Matching instead to the hadron resonance gas (HRG) at $135\,\mathrm{MeV}$ yields a sign change, but the dash-dotted curve continues to decrease where the lattice results turn upward. Fitting $g_6(T)$ to the band of Ref.~\cite{Borsanyi:2023wno} with the high-temperature prescription reproduces this upturn (solid curve). The fitted curve deviates from the results of Adam et al.~\cite{Adam:2025phc} at higher temperatures.

\begin{figure}[htbp]
	\centering
	\includegraphics[width=\textwidth]{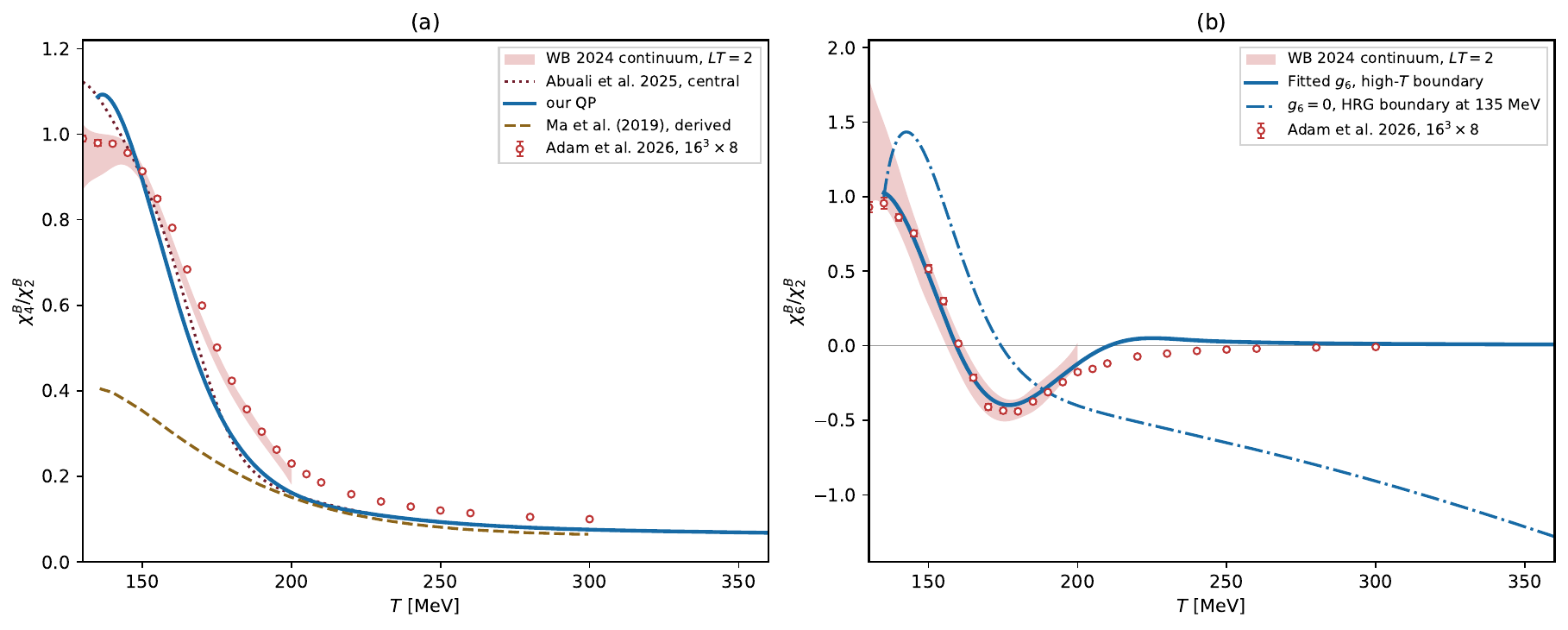}
	\caption{Panel (a):  $\chi_4^B/\chi_2^B$ compared to lattice QCD\cite{Abuali:2025tbd,Adam:2025phc, Borsanyi:2023wno}. The solid blue curve corresponds to our quasiparticle model with $g_6(T)$  fitted  to the lattice results of ref.\cite{Borsanyi:2023wno} with high-T boundary condition.  Dashed brown curve corresponds to quasiparticle model of ref. \cite{Ma:2018bwf}. Panel (b): $\chi_6^B/\chi_2^B$ compared to lattice QCD\cite{Abuali:2025tbd,Adam:2025phc, Borsanyi:2023wno}.   Dashed-dotted blue curve corresponds $g_6(T)=0$ with HRG boundary condition. }
	\label{fig:chiB_ratio}
\end{figure}

Figure \ref{fig:chiB_ratio} shows the ratios $\chi_4^B/\chi_2^B$ and $\chi_6^B/\chi_2^B$  at vanishing chemical potentials. The shaded bands show the continuum-extrapolated results of \cite{Borsanyi:2023wno} at fixed aspect ratio $LT=2$. The open symbols show the results of \cite{Adam:2025phc} on a $16^3\times8$ lattice with the same aspect ratio. 

The ratio $\chi_4^B/\chi_2^B$ probes the baryon charge of the thermal excitations~\cite{EjiriCharges}. In a dilute Boltzmann gas of baryons and antibaryons with $|B|=1$, the baryonic pressure is proportional to $\cosh(\mu_B/T)$. At $\mu_B=0$ all even derivatives of this factor are unity, so both $\chi_4^B/\chi_2^B$ and $\chi_6^B/\chi_2^B$ approach one. Repulsive interactions can modify these ideal-HRG ratios~\cite{KartheinHRG,VovchenkoVDW}. In the massless free-quark limit, $\mu_q=\mu_B/3$ and the pressure is quartic in $\mu_q/T$, giving $\chi_4^B/\chi_2^B=2/(3\pi^2)$ and $\chi_6^B/\chi_2^B=0$.

Figure~\ref{fig:chiB_ratio}(a) shows the decrease of $\chi_4^B/\chi_2^B$ between these regimes. Both quasiparticle models lack explicit $|B|=1$ states, so the dilute HRG limit does not follow automatically. Our ratio falls below the band of Ref.~\cite{Borsanyi:2023wno} over much of the crossover region and lies closer to the ratio constructed from the inputs used in our calibration~\cite{JahanParotto2025,Abuali:2025tbd}. The lower peak in $\chi_4^B$ in the model of Ma et al.~\cite{Ma:2018bwf} gives a still smaller ratio in this region.

In Fig.~\ref{fig:chiB_ratio}(b), the lattice ratio $\chi_6^B/\chi_2^B$ changes sign and develops a negative minimum near the crossover. Analyses based on $O(4)$ scaling relate a negative sixth-order cumulant near the crossover to the chiral contribution to the free energy~\cite{FrimanScaling}. Interacting HRG calculations also yield a strongly nonmonotonic sixth-order ratio~\cite{VovchenkoVDW}. In our model, Eq.~\eqref{eq:sixth_boundary} provides a direct way to test how much of the observed structure depends on the boundary prescription.

With $g_6=0$, matching to the hadron resonance gas value at
$T=135\,\mathrm{MeV}$ yields a sign change near $174\,\mathrm{MeV}$.
The ratio then continues to decrease across the plotted range, while
the lattice results indicate a recovery toward zero after the minimum.
With the high-temperature boundary condition and $g_6(T)$ fitted to
the Bors\'anyi et al.\ $\chi_6^B$ band, our quasiparticle model
reproduces the negative structure in the crossover region and the
subsequent trend toward zero. Because the fit uses $\chi_6^B$ itself,
agreement with the Bors\'anyi et al.\ ratio\cite{Borsanyi:2023wno} partly reflects this
calibration.

\section{Conclusion}
\label{secIV}
We developed an entropy-preserving quasiparticle model of $2+1$-flavour
QCD matter at finite baryon chemical potential. The model retains the
ideal-gas form of the entropy density evaluated with medium-dependent
quasiparticle masses. We reconstruct the pressure by integrating this
entropy density at fixed $\mu_B$ from a specified reference pressure.
The resulting baryon density satisfies the Maxwell relation by
construction and contains a correction $\Delta n_B$ to the
quasiparticle occupation-number density. The same correction contributes
$\mu_B\Delta n_B$ to the energy density.

For the mass parametrization and reference pressure used here,
$\Delta n_B$ accounts for approximately $30\%$ of the full baryon density
at $T=200\,\mathrm{MeV}$ for $\mu_B=100$--$400\,\mathrm{MeV}$.
Its relative contribution decreases to about $16\%$ at
$T=300\,\mathrm{MeV}$. These values quantify the decomposition of the
baryon density within the model and depend on the assumed
finite-density continuation of the masses and on the reference pressure.

We calibrated the effective coupling to the HotQCD entropy density and
to reconstructed lattice results for $\chi_2^B$ and $\chi_4^B$.
At $\mu_B=0$, the resulting equation of state broadly agrees with
HotQCD and reproduces the broad maximum of the trace anomaly near
$190\,\mathrm{MeV}$. The model misses the shallow minimum in the
squared sound speed near the crossover. At finite $\mu_B$, the
$\mathcal{O}(\mu_B^2)$ contribution to the change in the trace anomaly
broadly follows the lattice estimates, while the full model shows
larger deviations at low temperature as $\mu_B$ increases.
The calibrated susceptibilities capture the rise of $\chi_2^B$ and
the peak and subsequent decrease of $\chi_4^B$, with quantitative
differences near $\chi_4^B$ peak.

The sixth-order susceptibility is sensitive to both the boundary
condition and the explicit sixth-order term in the effective coupling.
With $g_6=0$, the high-temperature boundary condition gives a positive
$\chi_6^B$ throughout the temperature interval shown. Matching to the
hadron resonance gas estimate at $135\,\mathrm{MeV}$ yields a sign
change, followed by a continued decrease where the lattice results
turn upward. Fitting $g_6(T)$ to the Bors\'anyi et al.\ band with the
high-temperature boundary condition reproduces the negative structure
and the subsequent trend toward zero in both $\chi_6^B$ and
$\chi_6^B/\chi_2^B$. The fitted curve departs from the Adam et al.\
results at higher temperatures. The comparison shows that a sign
change alone is insufficient to establish the need for an explicit
sixth-order coupling. The temperature dependence of $\chi_6^B$ across
and above the crossover provides a more discriminating test once the
boundary condition is specified.

\bibliography{bib_qpm}
\end{document}